\documentclass[11pt]{article}
\usepackage[T1]{fontenc}
\usepackage[numbers,sort&compress]{natbib}
\usepackage{amsmath,amsthm,nicefrac}
\usepackage{amsfonts, amstext}
\usepackage{cases}
\newcommand{\fallbackfonts}{\IfFileExists{lmodern.sty}{\usepackage{lmodern}}{}}
\IfFileExists{libertine.sty}{%
  \IfFileExists{newtxmath.sty}{%
    \usepackage{libertine}
    \usepackage[libertine]{newtxmath}
  }{\fallbackfonts}%
}{\fallbackfonts}

\usepackage{typearea}
\typearea{14}
\usepackage[font={small,it}]{caption}

\usepackage{setspace}
\IfFileExists{thm-restate.sty}{\usepackage{thm-restate}}{}

\usepackage[shortlabels]{enumitem}
\usepackage[breaklinks]{hyperref}
\hypersetup{colorlinks=true,%
            citebordercolor={.6 .6 .6},linkbordercolor={.6 .6 .6},%
citecolor=blue,urlcolor=black,linkcolor=blue}

\usepackage[nameinlink]{cleveref}
\Crefname{algocf}{Algorithm}{Algorithms}
\crefname{algocfline}{line}{lines}
\Crefname{invariant}{Invariant}{Invariants}
\Crefname{claim}{Claim}{Claims}
\Crefname{corollary}{Corollary}{Corollaries}
\Crefname{subclaim}{Subclaim}{Subclaims}

\usepackage{epsfig}
\usepackage{amsthm}

\usepackage{mathrsfs}
\usepackage{xspace}
\IfFileExists{soul.sty}{\usepackage{soul}}{}
\usepackage{latexsym}
\IfFileExists{bbm.sty}{\usepackage{bbm}}{}

\usepackage{framed}

\usepackage[dvipsnames]{xcolor}
\definecolor{DarkGray}{rgb}{0.66, 0.66, 0.66}
\definecolor{DarkPowderBlue}{rgb}{0.0, 0.2, 0.6}
\definecolor{fluorescentyellow}{rgb}{0.8, 1.0, 0.0}
\definecolor{cerulean}{rgb}{0.0, 0.48, 0.65}
\definecolor{bleudefrance}{rgb}{0.19, 0.55, 0.91}

\IfFileExists{algorithm2e.sty}{%
  \usepackage[ruled,vlined,linesnumbered,algonl]{algorithm2e}
  \SetEndCharOfAlgoLine{}
  \SetKwComment{Comment}{\footnotesize$\triangleright$\ }{}
  \SetCommentSty{mycommfont}
}{}

\IfFileExists{thmtools.sty}{\usepackage{thmtools}}{}

\allowdisplaybreaks

\newcounter{note}[section]

\ifdefined\sethlcolor\sethlcolor{fluorescentyellow}\fi

\newcommand{\initOneLiners}{%
    \setlength{\itemsep}{0pt}
    \setlength{\parsep }{0pt}
    \setlength{\topsep }{0pt}
}

\newtheorem{theorem}{Theorem}[section]
\newtheorem{lemma}[theorem]{Lemma}

\theoremstyle{definition}

\theoremstyle{remark}

\makeatletter 
\renewcommand{\theinvariant}{(I\@arabic\c@invariant)}
\makeatother

\newcommand{\EE}{\mathbb{E}}

\newcommand{\suppV}{X_+}

\newcommand{\junk}[1]{}
\newcommand{\eat}[1]{}

\renewcommand{\setminus}{\smallsetminus}

\newif\ifhideproofs

\ifhideproofs
\usepackage{environ}
\NewEnviron{hide}{}

\fi

\usepackage{xr}
\usepackage{mathtools}

\DeclarePairedDelimiterX{\expectarg}[1]{[}{]}{%
	\ifnum\currentgrouptype=16 \else\begingroup\fi
	\activatebar#1
	\ifnum\currentgrouptype=16 \else\endgroup\fi
}

\DeclarePairedDelimiterX{\nicesetarg}[1]{\{}{\}}{%
	\ifnum\currentgrouptype=16 \else\begingroup\fi
	\activatebar#1
	\ifnum\currentgrouptype=16 \else\endgroup\fi
}

\newcommand{\innermid}{\nonscript\;\delimsize\vert\nonscript\;}
\newcommand{\activatebar}{%
	\begingroup\lccode`\~=`\|
	\lowercase{\endgroup\let~}\innermid 
	\mathcode`|=\string"8000
}

\numberwithin{equation}{section}

\title{The Randomized $k$-server Conjecture is True, for i.i.d.\ Requests}
\author{
Ravi Kumar\thanks{Google Research, Mountain View. Email: {\tt ravi.k53@gmail.com}.}\and
Roie Levin\thanks{Department of Computer Science, Rutgers University. Email: {\tt roie.levin@rutgers.edu}.}\and 
Joseph (Seffi) Naor\thanks{Department of Computer Science, Technion. Email: {\tt naor@cs.technion.ac.il}. Supported in part by ISF grant 3001/24 and United States–Israel BSF grant 2022418.}\and
Debmalya Panigrahi\thanks{Department of Computer Science, Duke University. Email: {\tt debmalya@cs.duke.edu}. Supported in part by NSF grant CCF-2329230. Part of this research was conducted as a visiting faculty researcher at Google Research.}}
\date{}

\begin{document}
\maketitle

\begin{abstract}
We give a deterministic $O(\log k)$-competitive algorithm for stochastic $k$-server on any
$n$-point metric space when requests are drawn  i.i.d.\  from a known distribution. 
We analyze a fixed-center policy
that places one server at each center of an (approximately) optimal weighted $k$-median solution for the request distribution and serves each request via a round trip from its nearest center.
This strategy was known to achieve an expected cost within a constant factor of
that of the optimal \emph{online} policy. We show that it is also $O(\log k)$-competitive against
the \emph{offline} optimum, and this ratio is tight. This separates the stochastic problem from adversarial $k$-server, whose
optimal (randomized) competitive ratio is $\Theta(\log^2 k)$. 
\end{abstract}

\section{Introduction}

In the $k$-server problem~\cite{MMS90}, an algorithm moves $k$ servers 
to serve a sequence of online requests in an $n$-point 
metric space. A request specifies a point
that some server must visit before the next request is revealed. The objective is to minimize the
total distance traveled by the servers. If the requests are adversarial, a long line of work 
has eventually 
resulted in tight bounds of $k$~\cite{MMS90,CoesterKoutsoupiasZbysinski2026} 
and $\Theta(\log^2 k)$ \cite{BubeckCoesterRabani2023,OpenAI2026KServer} respectively 
for deterministic and randomized algorithms for this problem. 

We consider the {\em stochastic} version of this problem, where the 
requests are i.i.d.\ draws from a known distribution. In this case, a folklore algorithm 
is the \emph{fixed-center policy} that places one server at each center of an (approximately) optimal 
weighted $k$-median solution for the request distribution. 
Each request is then served by a round trip from its nearest center. 
The fixed-center policy is known to achieve an expected cost within a constant factor of
that of the optimal online policy~\cite{CG06}.\footnote{The {\em optimal online policy} is given by the optimal
solution to the Markov decision process defined by the stochastic problem. However, computing
this optimal policy requires exponential time, which motivates studying approximations to it.} 
In this paper, we consider competitive analysis 
of stochastic $k$-server, i.e., our benchmark is the expected cost of the {\em offline optimum} for
the realized instance. 

Our main result is to show that the fixed-center algorithm is $O(\log k)$-competitive with
the offline optimum. This separates the stochastic problem from adversarial $k$-server, whose
optimal (randomized) competitive ratio is $\Theta(\log^2 k)$. The
$O(\log k)$ bound is tight for stochastic $k$-server even for uniform requests on a uniform metric.

\subsection{Our Result}

Let $(X,d)$ be an $n$-point metric with diameter $\Delta$, and let $p_v$ be the probability of a
request at $v\in X$, where $p = (p_v)_{v \in X}$ is the distribution;
let $\suppV = \mathrm{supp}(p)$.  
We consider $2\le k<n$. (A single server moves directly from request to
request at optimal cost, and $k\ge n$ servers can cover the metric space and incur no service 
cost.) For a nonempty set $S\subseteq X$, let $d(v,S)=\min_{u\in S}d(v,u)$ and define
\[
    \Phi(S)=\sum_{v\in X}p_v\ d(v,S),
    \qquad
    C_j=\min_{\substack{S\subseteq X\\|S|=j}}\Phi(S)
    \quad (1\le j\le n).
\]

A \emph{fixed-center policy} chooses a set $S$ of
$k$ centers, moves one server from its initial location to each center at the first request, and serves each
request by a round trip from its nearest center in $S$. 
Let $\mathrm{ALG}_T$ and $\mathrm{OPT}_T$ be
the costs of this policy and the offline optimum on the first $T$ requests, starting from the
same configuration. 

\begin{theorem}\label{thm:main}
On an $n$-point metric space, for any $\rho \geq 1$, 
for any known i.i.d.\ request distribution $p$ and any set $S$
with $|S| = k$ and $\Phi(S)\le\rho\ C_k$, the fixed-center policy satisfies
\[
    \EE[\mathrm{ALG}_T]\le O(\rho \log k)\, \left( \EE[\mathrm{OPT}_T]+ k \Delta \right),
    \qquad \mbox{for any $T \geq 1$}.
\]
\end{theorem}
(Note that the additive term on the RHS is independent of $T$ and $p$.)
A constant-factor approximation for weighted $k$-median (e.g.,~\cite{JainVazirani2001}) 
yields $\rho = O(1)$, and therefore gives a polynomial-time $O(\log k)$-competitive algorithm
for stochastic $k$-server. This bound is tight, even
for uniform i.i.d.\ requests on $k+1$ points at unit pairwise distance, where the competitive
ratio is at least $H_k=\sum_{i=1}^k 1/i$. (See \Cref{app:paging} for a proof of
this well-known lower bound, which we include for completeness.)

\subsection{Overview of Techniques}

Once the servers are at their centers, the fixed-center policy pays at most
$2\rho C_k$ per request in expectation. Our goal is to show that even a
clairvoyant schedule pays $\Omega(C_k/\log k)$ per request on average, up to
an additive term in the total cost. We use a charging argument that 
redistributes the optimal offline cost to edges on offline server paths, 
i.e., consecutive
pairs of requests served by the same offline server. Then, we use these
charges to build a median solution that connects the charges to the 
optimal $k$-median cost $C_k$.

\noindent{\bf Charging the offline paths.}
A key idea is to create a continuous timeline and place the discrete
sequence of requests on this timeline.
We place the first request at time zero and visualize the remaining i.i.d.\
requests as being generated by independent Poisson clocks of rate $p_u$ at
each location $u$. The superposition of these clocks
is a Poisson process of rate $1$, with request locations drawn independently
from $p$.

For a request at a location $v$, let
$E_u$ denote the interval to the next request at location $u$. If the same server
next serves a request at $u$, the time between its two services is at least
$E_u$. For a scale $s>0$, the elapsed time plus $s$ times the movement
between the two services is therefore at least
$h_s(v)=\min_{u\in \suppV}\{E_u+s\,d(v,u)\}$,
even when the server chooses its next request with full knowledge of the
future. Let $F(s)$ be the average of this minimum over the clocks and the
request location. Along each server path, the elapsed times telescope and
contribute at most the length of the timeline. The clocks have total rate
1, so the $k$ paths account for at most $k$ units of elapsed time per
request on average. Any excess charge must come from movement, giving a
lower bound of $(F(s)-k)/s$ on the expected offline cost per request
(Lemma~\ref{lem:paths}).

\noindent{\bf Connection to the median problem.}
At this point, the question becomes that of lower bounding $(F(s)-k)/s$,
which is an expression about independent exponential clocks $E_u$
at locations $u\in \suppV$, and their mutual distances in the metric space.
With the clocks fixed, let each location $v$ choose the destination with the
smallest charge, as in $h_s(v)$. The chosen destinations form a set of centers.
We show that the expected number of centers is $F(s)$, and that the expected 
connection cost of these assignments is $F'(s)$. Thus, the optimal expected 
median cost with $F(s)$ centers in expectation gives a lower bound on the growth 
of $F(s)$.

At $s=0$, every location chooses the first clock to ring, i.e., $F(0)=1$.
We want to get $F(s)$ past $k$ without making $s$ too large. When there
are few centers, the connection cost is large, and hence, $F(s)$ grows quickly. 
Further, we show that 
even with $k$ centers on average, the optimal connection cost is at least 
$C_k/2$. 
By convexity in the expected number of centers, this optimal cost stays above a line through 
$k$ that is no steeper than the cost at $k$ itself. This bounds
$F'(s)$ from below in terms of $F(s)$, and solving from $F(0) = 1$
gives a choice of $s$ with $(F(s) - k)/s = \Omega(C_k/\log k)$ (\Cref{sec:combination}).

\subsection{Related Work}

The $k$-server problem has a rich history that we survey briefly.

\noindent{\bf Adversarial $k$-server and paging.}
The adversarial (and most famous) version of the $k$-server problem was introduced by Manasse, McGeoch, and Sleator in 1988 \cite{MMS90}. A long line of results over several decades \cite{G91,CL91,C+,BKRS92,Kou94,FRR,KP95,Kou99,Seiden,BK04,BM05,CL06,CMP08,Nagy-Gyorgy09,BansalBMN15,BCLLM18,buchbinder2019k,CK21} has recently culminated in deterministic competitive ratio upper/lower bounds of $k$ due to Coester, Koutsoupias, and Zbysiński~\cite{CoesterKoutsoupiasZbysinski2026}/Manasse et al.~\cite{MMS90}
and randomized upper/lower bounds of $\Theta(\log^2 k)$ due to OpenAI \cite{OpenAI2026KServer}/Bubeck, Coester, and Rabani~\cite{BubeckCoesterRabani2023} respectively. The special case of the uniform metric (or weighted star) is equivalent to paging (or weighted paging) and is particularly well studied \cite{belady,F+,GS,Y94,BBN07}. 

\noindent{\bf Stochastic $k$-server.}
Cogill and Lall~\cite{CG06} showed that the following simple strategy is $2$-competitive against the optimal online policy for stochastic $k$-server under i.i.d.\ requests. Place the servers at the $k$ centers of an optimal weighted $k$-median solution, where the weight at $v$ is the probability $v$ is requested in any time step. When a request arrives at location $v$, use the nearest server to serve the request, then immediately return that server to its center. The analysis is also simple: any online policy, given its server configuration at time $t-1$, pays in expectation at least the $k$-median objective evaluated at its $t-1$ configuration. Hence the Cogill and Lall policy, which costs in expectation $2T$ times the optimal $k$-median cost, is also within a factor of $2$ of the cost of any other online policy. Dehghani et al.~\cite{DehghaniEtAl2017} later generalized the problem to independent but non-identical requests from a sequence of known distributions. They show an $O(\log n)$-competitive algorithm against the optimal online policy.

There is also a body of work focusing on the special case of stochastic paging. It is well known that the tight bound of $\Theta(\log k)$ for the adversarial model is witnessed by a simple i.i.d.\ stochastic instance (see \Cref{app:paging}). Nevertheless, one can obtain algorithms that are $O(1)$-competitive against the optimal online policy in several generalizations of the i.i.d.\ stochastic setting \cite{LPR99,PV25,KarlinPR00}, as well as $o(\log k)$ bounds for structured distributions \cite{KumarLevinNaorPanigrahi2026}.

\noindent{\bf Concurrent work.}
Concurrent to our work, Christou independently proved $O(\log k)$ competitiveness for the same
fixed-center policy for stochastic $k$-server~\cite{Christou2026}. There are some similarities
in the techniques used by the two papers, but the proof details are quite different.

\section{Fixed-Center Policy}\label{sec:algorithm}

Choose a set $S$ of $k$ centers with $\Phi(S)\le\rho\ C_k$,
i.e., a $\rho$-approximation to an optimal weighted $k$-median solution for the 
request distribution $p$ (e.g.,~\cite{JainVazirani2001}). At the first
request, move one server to each center, at total cost at most $k\Delta$. To serve a request at
$v$, move the server from its nearest center to $v$ and back. The round trip costs $2d(v,S)$,
so
\begin{equation}\label{eq:online}
    \EE[\mathrm{ALG}_T]\le k\Delta+2T\Phi(S)\le k\Delta+2\rho T C_k.
\end{equation}

When $C_k=0$, every location of positive request probability is already covered after
initialization (hence \Cref{thm:main} holds trivially). Henceforth assume $C_k>0$; in particular, $|\suppV|>k$. To complete the proof, we will establish the following lower bound
on $\mathrm{OPT}_T$:
\begin{equation}\label{eq:main-lower}
    T C_k\le O(\log k)\bigl(\EE[\mathrm{OPT}_T]+k\Delta\bigr).
\end{equation}

\subsection{Charging Offline Server Paths}\label{sec:paths}

To lower bound $\mathrm{OPT}_T$, we use a local charging scheme that charges the
edges of offline server paths connecting the sequence of requests served by 
each server in an offline optimal solution. For the purpose of this charging, we 
introduce a continuous timeline and describe how the request sequence
is mapped to the timeline. Let $\tau_t$ denote the time (on this timeline)
for the $t$th request.
Place the first request at time $\tau_1=0$, with location drawn from $p$. For the remaining
requests, run independent Poisson processes of rates $p_u$ at each location $u\in \suppV$,
independently of the first request. Combined, the requests after time zero form a Poisson
process of rate $1$, with arrival locations drawn independently from $p$. This generates
the i.i.d.\ request sequence with mean inter-arrival time of $1$.

Let $s$ be a parameter to be chosen later.  On each edge of an offline
server path, we charge the elapsed time between its two requests plus
$s$ times the distance between their locations.  Thus, along each
path, the elapsed times telescope, while the ($s$-scaled)
distances sum to at most $s$ times the distance traveled by
that server.  

After a request $v \in \suppV$, the waiting times 
$E_u$ until the next request at each $u \in \suppV$ are independent
exponential variables of rate $p_u$.  If the server visits
$u$ next, the elapsed time is at least $E_u$.  Even though the
offline schedule chooses $u$ clairvoyantly, the edge charge is
always at least the minimum over all $u \in \suppV$.  Define
\[
    h_s(v):=\min_{u\in \suppV}\{E_u+s\,d(v,u)\},
    \textrm{ and } F(s)=\sum_{v\in \suppV}p_v\,\EE[h_s(v)],
\]
where $F(s)$ averages over both the clocks and a request location
$v$ drawn from $p$.   
Telescoping the elapsed times along the $k$ offline server paths
yields the following lower bound on $\EE[\mathrm{OPT}_T]$.
\begin{lemma}\label{lem:paths}
For every $s>0$ and $T\ge 1$,
\[
    \EE[\mathrm{OPT}_T]+k\Delta\ge \frac{T}{s}\bigl(F(s)-k\bigr).
\]
\end{lemma}

\begin{proof}
Let $r_t$ denote the location of request $t$, and let $q_t$ denote $h_s(r_t)$ evaluated using
the residual clocks after time $\tau_t$.  By the memorylessness property of the
Poisson process, the residual clocks after time
$\tau_t$ are independent exponential random variables, independent of $r_t$.
Since $r_t$ is distributed as $p$, we have
$\EE[q_t]=F(s)$.
For each $j>t$, let $r_j$ be the location of request $j$. The
first request at $r_j$ after time $\tau_t$ happens at or before time $\tau_j$. Therefore,
\begin{equation}\label{eq:successor}
    q_t\le \tau_j-\tau_t+s\,d(r_t,r_j).
\end{equation}

Assign each request $t \in \{ 1, \ldots, T \}$ to a server that serves it in an optimal offline schedule. List each
server's assigned requests in order and append the same extra request $r_{T+1}$ (arriving at time $\tau_{T+1}$) to each
nonempty list. This gives every request $t\le T$ a successor. The original edges have total
length at most $\mathrm{OPT}_T$ by the triangle inequality, and the appended edges add at
most $k\Delta$. The elapsed times telescope to at most $\tau_{T+1}$ on each server path. Summing
\eqref{eq:successor} over all successor edges gives
\[
    \sum_{t=1}^T q_t\le k\tau_{T+1}+s\bigl(\mathrm{OPT}_T+k\Delta\bigr).
\]
Taking expectations and using $\EE[\tau_{T+1}]=T$ proves the bound.
\end{proof}

\subsection{Growth of $F(s)$}\label{sec:centers}

To obtain \eqref{eq:main-lower} from \Cref{lem:paths},
we need a scaling factor $s$ that satisfies
\[
    \frac{F(s)-k}{s}=\Omega\left(\frac{C_k}{\log k}\right).
\]
The function $F$ depends only on the metric and the request distribution. At $s=0$, every
point chooses the first clock to ring, whose waiting time has mean one, so $F(0)=1$. As $s$
increases, $h_s(v)$ is nondecreasing. For each realization of the clocks, every point $v\in \suppV$
eventually chooses itself. Thus $h_s(v)$ increases to $E_v$, and by monotone convergence,
$F(s)$ increases to $\sum_{v\in \suppV}p_v\,\EE[E_v]=|\suppV|$. 

To choose $s$, we start by lower bounding how quickly $F(s)$ increases from its initial value of $1$ to its final value of $|\suppV|$. 
For any $b\in[1,n]$, let $P(b)$ be the minimum of $\EE[C_L]$ over random
integers $L\in\{1,\ldots,n\}$ with $\EE[L]=b$. Thus $P(b)$ is the optimal expected median cost
when the number of centers can vary with mean $b$. 

\begin{lemma}\label{lem:centers}
The function $F$ is continuous at $s = 0$, differentiable for $s>0$, and satisfies
\begin{equation}\label{eq:median-growth}
    F'(s)\ge P(F(s)).
\end{equation}
\end{lemma}

\begin{proof}
Fix $s > 0$.  For a fixed realization of the clocks, let $c_s(v)$ be the minimizer of $E_u+s\,d(v,u)$ over
$u\in \suppV$; the minimizer is almost surely unique 
since the clocks are
independent and continuous. Consider the set of centers
\[
    \mathcal{C}_s=\{u\in \suppV:\exists v\in \suppV,\ c_s(v)=u\}.
\]
First, we note that a point is a center iff it is its own minimizer.
Indeed, if $c_s(v)=u$ and $c_s(u)=w\ne u$, then
\[
    E_w+s\,d(v,w)
    \le E_w+s\,d(u,w)+s\,d(v,u)
    < E_u+s\,d(v,u),
\]
which contradicts $c_s(v)=u$.

Now, fix $v\in \suppV$ and condition on all clocks other than $E_v$. With
$H=\min_{u\ne v}\{E_u+s\,d(v,u)\}$ (which is well-defined since $|\suppV| \geq 2$), the point $v$ is a center exactly
when it is its own minimizer, i.e., when $E_v<H$. Further, we have
$h_s(v)=\min(E_v,H)$. The exponential distribution gives
\[
    \Pr(E_v<H\mid H)=1-e^{-p_v H}
    =p_v\int_0^H e^{-p_v t}\,\mathrm dt
    =p_v\,\EE[h_s(v)\mid H].
\]
Taking expectations and summing over $v$ gives $F(s)=\EE[|\mathcal{C}_s|]$.

At any fixed $s>0$, the almost surely unique minimizer remains optimal in a neighborhood
of $s$, so the derivative of $h_s(v)$ there is $d(v,c_s(v))$. All the terms have slopes in
$[0,\Delta]$, so the difference quotients of $h_s(v)$ are bounded by $\Delta$. We can
therefore differentiate under the expectation to obtain
\[
    F'(s)=\EE\!\left[\sum_{v\in \suppV}p_v\,d(v,c_s(v))\right].
\]
For each realization, the assignments $v\mapsto c_s(v)$ use $L=|\mathcal{C}_s|$ centers, where $c_s(v) \in \mathcal{C}_s$
implies $d(v, c_s(v)) \geq d(v, \mathcal{C}_s)$ and hence
the sum is at least $\Phi(\mathcal{C}_s) \geq C_L$. The expected value of $L$ is $F(s)$, and the definition of
$P$ now gives $F'(s)\ge\EE[C_L]\ge P(F(s))$.
\end{proof}

Next, we establish a lower bound on the value of $P(k)$ 
in terms of $C_k$. Note that the latter is the optimal
connection cost when the number of centers is
deterministically $k$, while the former is the expected
optimal connection cost for a distribution where the 
expected number of centers is $k$.

\begin{lemma}\label{lem:rounding}
$P(k)\ge C_k/2$.
\end{lemma}

\begin{proof}
First, note that minimizing $\EE[C_L]$ over distributions on $\{1, \ldots, n \}$ subject to $\EE[L] = k$ is an LP with two equality constraints, so its optimum is attained by a distribution
supported on at most two integers. 

If $P(k)=C_k$, the claim holds. Otherwise, the point $(k,P(k))$ lies on a segment joining
points for two optimal center sets $A$ and $B$ with $|A|<k<|B|$ (where $\Phi(A) = C_{|A|}$ and $\Phi(B) = C_{|B|}$). Let $\alpha$ be the weight on
$A$ in this mixture. The expected size is $k$, so
\[
    \alpha=\frac{|B|-k}{|B|-|A|},
    \qquad P(k)=\alpha\Phi(A)+(1-\alpha)\Phi(B).
\]
If $\alpha\ge 1/2$, add $k - |A|$ arbitrary points
from $X \setminus A$ to $A$ to obtain a set of size $k$ and cost at most
$\Phi(A)\le 2P(k)$.

If $\alpha<1/2$, start with $B$ and delete $|B|-k$ centers. Before deleting any centers,
keep one nearest center $b_a\in B$ for each $a\in A$. This gives each point a way to reconnect
through its nearest center in $A$ if it loses its nearest center in $B$. At least $|B|-|A|$
centers of $B$ are available for deletion. Delete a uniformly random subset of $|B|-k$ of
them, leaving a set $B'$ of size $k$. Each center of $B$ is deleted with probability at most
$\alpha$.

For a point $v$, let $a$ and $b$ be its nearest centers in $A$ and $B$, respectively. If $b$
is kept, $v$ can still connect to it at cost $d(v,B)$. If $b$ is deleted, $v$ can connect to
$b_a$, at cost at most
\[
    d(v,b_a)\le d(v,a)+d(a,b_a)
    \le d(v,a)+d(a,b)\le 2d(v,A)+d(v,B).
\]
Thus the expected increase in the connection cost of $v$ is at most $2\alpha d(v,A)$. Summing
with weights $p_v$ gives $\EE[\Phi(B')]\le \Phi(B)+2\alpha\Phi(A)\le 2P(k)$, where the last
inequality uses $1-\alpha>1/2$. This proves $C_k\le 2P(k)$ by rounding a mixture of two sets, as
in bi-point rounding for $k$-median~\cite{JainVazirani2001,LiSvensson2016}.
\end{proof}

\subsection{Proof of \Cref{thm:main}}\label{sec:combination}

By \Cref{lem:paths}, our task is to find a scale $s$
for which $(F(s)-k)/s$ is large, and we will do so by solving the
differential inequality given in \eqref{eq:median-growth}.

Let $\lambda=P(k)-P(k+1)$ for $1 < k < n$. For each integer $1<j<n$, an equal
mixture of optimal budgets of means $j-1$ and $j+1$ has mean $j$,
so $P(j)\le (P(j-1)+P(j+1))/2$. Rearranging, we get that the savings $P(j)-P(j+1)$
are nonincreasing with $j$, which implies that
$P(j)\ge P(k)-\lambda(j-k)$ for every integer $j \in [1,n]$. Since a fixed budget of $j$ is feasible at mean $j$, we have
$C_j\ge P(j)$. For any $b\in[1,n]$, take a random budget $L$
attaining $P(b)$. Averaging the integer bound gives
\[
    P(b)=\EE[C_L]\ge\EE[P(L)]\ge P(k)-\lambda(b-k).
\]
At $b=n$, this gives $(n-k)\lambda\ge P(k)-P(n)=P(k)>0$,
where $P(n) = C_n = 0$ and $P(k)\ge C_k/2>0$ by \Cref{lem:rounding}.
Since $P(k+1)\ge 0$, we conclude that $0<\lambda\le P(k)$.

Substituting the linear bound into \eqref{eq:median-growth} gives
\[
    F'(s)\ge P(F(s))\ge P(k)-\lambda(F(s)-k).
\]
Multiplying by $e^{\lambda s}$ and collecting the terms involving
$F$ gives
\[
    \frac{\mathrm d}{\mathrm ds}
    \bigl(e^{\lambda s}(F(s)-k)\bigr)
    \ge P(k)e^{\lambda s}.
\]
Integrating from $0$ to $s$ and using $F(0)=1$, we obtain
\[
\begin{aligned}
    F(s) - k
    &\ge \frac{P(k)}{\lambda}
       -\left(k-1+\frac{P(k)}{\lambda}\right)e^{-\lambda s}
    \ge \frac{P(k)}{\lambda}\bigl(1-ke^{-\lambda s}\bigr),
\end{aligned}
\]
where the last step used $P(k)/\lambda\ge 1$. Choosing $s=\ln(2k)/\lambda$, applying \Cref{lem:rounding}, and rearranging, we get
\[
    \frac{F(s)-k}{s}
    \ge \frac{P(k)}{2\ln(2k)}
    \ge \frac{C_k}{4\ln(2k)}.
\]
\Cref{lem:paths} therefore gives
$T C_k\le 4\ln(2k)\bigl(\EE[\mathrm{OPT}_T]+k\Delta\bigr)$.
Substituting into \eqref{eq:online} yields
\[
    \EE[\mathrm{ALG}_T]
    \le k\Delta+
       8\rho\ln(2k)\bigl(\EE[\mathrm{OPT}_T]+k\Delta\bigr), 
\]
which establishes \Cref{thm:main}.

\section{Closing Remarks}

In this paper we showed that a simple fixed-center policy is $O(\log k)$-competitive for the $k$-server problem when requests are drawn i.i.d.\ from a known distribution, matching the well-known lower bound. This separates the stochastic version from the adversarial version for which an $\Omega(\log^2 k)$ competitive ratio lower bound is known. We hope that this result motivates further study of beyond-worst-case settings.

The analysis introduces new techniques to relate the cost of the optimal $k$-server trajectories to the static weighted $k$-median cost, namely the exponential clock charging argument. We view a deeper understanding of such methods as an end in itself.

\paragraph{AI Disclosure.}
The $O(\log k)$ bound on the competitive ratio of the fixed-center policy was first
discovered by ChatGPT Astra 6 in September 2026. 
The initial proofs were long and complicated. The authors
substantially simplified the proofs over the next few months, 
with some help from ChatGPT
and Gemini. The current exposition is written by the authors, and 
they take full 
responsibility for its contents.

\bibliographystyle{plainnat}
\bibliography{stochastic-k-server-refs}

\appendix

\section{Paging lower bound}\label{app:paging}

Consider uniform i.i.d.\ requests on $k+1$ points at unit pairwise distance, with $k$ distinct
initial server locations. An online policy pays at least $T/(k+1)$ in expectation, since each
request has probability at least $1/(k+1)$ of finding its point unoccupied.

On a miss, a clairvoyant policy evicts the page whose next request is furthest in the future~\cite{belady}.
The next miss occurs when all $k$ previously cached pages have been requested. 
The intervals between misses have mean $(k+1)H_k$ by a standard coupon collector argument. 
Therefore, the expected number of misses per request tends to $1/((k+1)H_k)$ 
as $T \to \infty$, giving the lower bound.

\end{document}